# Magnetic Field and Interference Assessment for Compact Proton Synchrocyclotrons in Multi-Vault Clinical Facilities

**Serdar Charyyev[1,*], Xunjie Yu[2], Yu Gao[1], Zhuoran Jiang[1], Gregory Szalkowski[1], Lei Wang[1], Lawrie Skinner[1], Murat Surucu[1] and Yong Yang[1]**

[1]Department of Radiation Oncology, Stanford University, Palo Alto, CA, USA

[2]Mevion Medical Systems, Littleton, Massachusetts, USA

[*]Author to whom any correspondence should be addressed.

Electronic mail: charyyev@stanford.edu

# Abstract

**Background:** As compact proton therapy systems are increasingly installed adjacent to existing radiotherapy modalities within multi-room cancer centers, understanding electromagnetic compatibility becomes critical.

**Purpose:** This work evaluates magnetic field interference from a compact 10T superconducting synchrocyclotron (Mevion S250-FIT) on adjacent radiotherapy systems and assesses potential impacts on dosimetry and image quality.

**Methods:** Systematic magnetic field mapping was performed around the Mevion S250-FIT vault using a calibrated gaussmeter at 23 measurement points. Simulated predictions were compared with measurements. Pre-, during, and post-ramp-up assessments were conducted in adjacent ViewRay MR-Linac and CyberKnife vaults. For ViewRay, an MR-conditional 2D ion chamber array measured central-axis (CAX) dose and beam profiles at multiple gantry angles and field sizes, while a MagPhan RT phantom evaluated geometric distortion, signal-to-noise ratio, and uniformity under baseline, post-ramp-up without radiofrequency (RF), and post-ramp-up with RF activated conditions. For CyberKnife, a high-resolution CMOS detector assessed dosimetric performance, with orthogonal kV imaging evaluated for targeting accuracy.

**Results:** Field strengths ranged from 1.3–15.3 gauss at clinically relevant locations, and simulations generally exceeded measurements. The 5-gauss line extends 8 meters left-right and 4 meters in the other directions. Across all states, ViewRay CAX dose changed by at most 0.1% from baseline, flatness and symmetry did not change, and field size changed by 0.01 cm or less. Cine MRI showed banding artifacts during ramp-up. CyberKnife dose and field size changed by at most 0.001 cGy/MU and 0.05 mm pre- and post-ramp-up, and targeting was within 0.2 mm. Cyberknife checks during ramp-up showed charge changes of at most 0.2%. All QA parameters remained within tolerance.

**Conclusions:** In this facility, the Mevion S250-FIT fringe field was compatible with adjacent systems at steady state. We recommend avoiding synchrocyclotron ramp-up during ViewRay imaging. Findings are specific to the configuration evaluated, and the methodology may inform similar assessments elsewhere.

# Introduction

The adoption of compact proton therapy systems has accelerated due to their reduced footprint and integration capability within existing radiotherapy departments[1]. The Mevion S250-FIT represents a self-shielded superconducting synchrocyclotron that fits within standard linear accelerator vault dimensions[2–4]. This system makes proton therapy accessible to facilities seeking to add this modality without extensive construction requirements[5].

The 10 Tesla superconducting magnet core of these systems raises concerns about potential electromagnetic interference with adjacent radiotherapy equipment. Studies have shown that the installation of a 1.5T MR-Linac could adversely impact beam flatness and symmetry on nearby linear accelerators, necessitating additional beam steering to bring the beam parameters back within tolerance[6,7]. The synchrocyclotron also generates 11 kW radiofrequency (RF) power that could interfere with adjacent linear accelerators and imaging systems. Previous studies have demonstrated successful co-location of proton systems with MRI facilities when adequate separation distances and shielding are maintained[8]. Cheng et al. reported no MRI interference from a Mevion S250 system with a 2.8-meter wall-to-wall separation. Additionally, Hofman et al. established theoretical frameworks for predicting magnetic field interference between cyclotrons and MRI systems, demonstrating that magnetic fringe fields can be accurately modeled using dipolar field approximations for facility planning purposes[9].

Modern radiotherapy departments increasingly house multiple advanced treatment modalities in adjacent vaults. This trend[10] toward comprehensive multi-modality cancer centers represents the direction of modern radiation oncology, with our facility serving as a first-of-its-kind implementation. The ViewRay MRIdian system combines a 6MV linear accelerator with a 0.35T MR scanner for real-time image guidance[11,12]. CyberKnife systems represent small-field devices designed for stereotactic radiosurgery applications, employing orthogonal kV imaging pairs for precise target localization[13,14].

The electromagnetic environment created by a 10T synchrocyclotron presents potential interference through magnetic field effects on dosimetric equipment that could alter beam properties. Additionally, image quality degradation may occur in MR-guided systems through external field perturbations[15], while system interference could affect platforms relying on precise spatial localization and dosimetric output accuracy.

To our knowledge, this study is among the first to comprehensively assess magnetic field distribution around a compact proton synchrocyclotron in a multi-vault facility and its practical impact on adjacent radiotherapy systems.

# Methods and Materials

## Facility Layout

The study was conducted at a multi-vault radiotherapy facility with a recently installed Mevion S250-FIT proton therapy system, which is diagonally adjacent to a ViewRay MRIdian system and a CyberKnife system (Figure 1). The proton vault outer dimensions were $11.5×8.5×5.6$ $m^3$ (L×W×H). Both the ViewRay and CyberKnife vaults were positioned diagonally adjacent to the proton vault, which differs from typical left/right or front/back adjacent configurations found in other centers. This diagonal positioning has important implications for magnetic field exposure patterns that will be discussed relative to the isomagnetic field distribution.

## Magnetic Field Simulation and Measurement

The magnetic field distribution of the S250-FIT system was first evaluated using electromagnetic finite element analysis[16]. All simulations were performed and post-processed in SIMULIA Opera, version 2021 (Dassault Systèmes, FRANCE), to generate isomagnetic field lines surrounding the system. The computational model incorporated the superconducting coil geometry along with the nonlinear electromagnetic properties of the surrounding shielding materials. These simulations provided an estimation of magnetic field strength and its spatial distribution that were subsequently validated through direct measurements.

Systematic magnetic field measurements were performed using a calibrated vector/magnitude gaussmeters (Alpha Lab, Inc., Salt Lake City, UT, USA) positioned at 23 strategically selected points throughout the facility. The gaussmeter provides rapid magnetic field characterization in x, y and z directions with total-field magnitude, enabling tasks such as MRI fringe-field mapping (including the 5-gauss line). It offers user-configurable audio-visual alarms, USB datalogging and a measurement range of ±800 gauss. Measurements were obtained under two operational states: baseline with all systems powered down (we will refer as “pre-ramp-up”), and synchrocyclotron energized at full 10T field strength (we will refer as “post-ramp-up”) and RF activated (a state of the machine where RF system is switched on and begins frequency sweeping). The measurement grid extended from the synchrocyclotron isocenter to adjacent vault boundaries, with particular attention to equipment, patient, and operator locations .

## Dosimetric Assessment

Measurements were performed in three states: pre-ramp-up, during ramp-up, and post-ramp-up. The same procedures and tolerances were applied in each state, and changes are reported relative to pre-ramp-up values.

### *ViewRay MRIdian System*

An MR-conditional 2D Ion Chamber Array (IC Profiler-MR; Sun Nuclear Inc., Melbourne, FL, USA), calibrated for absolute dose measurement, was used to evaluate ViewRay’s dosimetric performance pre-, during, and post-ramp-up of the Mevion S250-FIT synchrocyclotron magnet. The IC Profiler was aligned to the external room lasers in a source-to-axis distance (SAD) setup with 4.9 cm of total buildup (0.9 cm inherent buildup with 4 cm solid water, assembled by a 3D-printed holder). The phantom was then sent to the machine isocenter for dosimetric measurements.

CAX dose and beam profiles were measured at different gantry angles (including 0°, 90° and 270°) and various field sizes (including 4×4 $cm^2$, 10×10 $cm^2$, 20×24 $cm^2$). Beam profiles were analyzed using the IC Profiler software (version 3.5.0.40).

### ***CyberKnife System***

The impact of the magnetic field on dosimetric performance of the CyberKnife system was evaluated by comparing the beam parameters measured pre-, during, and post-ramp-up of the magnetic field using a high-resolution, dose calibrated CMOS detector (myQA SRS, IBA Dosimetry, Schwarzenbruck, Germany). A total of four quality assurance (QA) plans were created for the measurements, comprising two fields, a large MLC field and a small 7.5 mm fixed field, each delivered at two head positions, 0 and 90 degrees. The 90-degree position represented the closest approach of the CyberKnife treatment head to the proton vault. At 0 degrees, the MLC field size was 115×100.1 mm (full open) but was reduced to 80×100.1 at 90 degrees to keep the field within the measurable area of the device due to the increased SAD of this node. The on-board orthogonal kV imaging system was used to align the phantom to the treatment position. For each field, the CAX dose and the beam profiles were measured and analyzed using the IBA myQA software (version 2.18.21.1). An in-house software was used to calculate the flatness, symmetry, and beam center from the beam measurements.

Routine CyberKnife QA checks in each state used a QA stereochecker for profile flatness and symmetry, a farmer-type ion chamber for the tissue phantom ration (TPR) (1.5 and 10 cm depth), and the same chamber for a raw charge at 200 MU.

## Image Quality Assessment

### ***ViewRay MRIdian System***

The MagPhan RT 820 (Phantom Laboratory, Inc, New York, USA) was used to assess the image quality. The phantom is 35×27×21 $cm^3$ in size and contains structures for evaluating geometric distortion, signal-to-noise ratio (SNR), feature set uniformity, slice thickness accuracy, and resolution. A detailed explanation of each test is provided in the Supplementary Materials. The phantom was aligned to the external room laser with torso coils in place. It was then sent to machine isocenter for imaging. The clinically used 3D balanced steady-state free precession sequence was acquired 1) pre-ramp-up of the magnet, 2) post-ramp-up of the magnet but without RF turned on, and 3) post-ramp-up of the magnet and with RF activated. Image quality was visually assessed and then analyzed quantitatively using Smári image analysis service (Phantom Laboratory, Inc, New York, USA).

To assess the real-time impact of the dynamic synchrocyclotron magnetic field on the adjacent MRI system, the ViewRay central frequency (cF) was monitored continuously during Mevion S250-FIT magnet ramp-up using the Adjustments tool on the Siemens MRI console. The converged cF was recorded at 15-minute intervals from baseline (pre-ramp-up) through full magnet energization. This protocol captured the temporal evolution of magnetic field perturbations and allowed assessment of the rate of magnetic field change effects on the MRI system's performance.

Field homogeneity was independently quantified using a 24-cm diameter spherical water phantom positioned at the ViewRay isocenter. Free induction decay (FID) signals were acquired at 30° angular increments around the phantom (12 measurements total), and the spectral full width at half maximum (FWHM) was calculated from each FID and converted to parts per million (ppm) relative to the main magnetic field. FID measurements were acquired pre-ramp-up, post-ramp-up and during the ramp-up.

In addition to the quantitative MagPhan and FID assessments, clinically relevant 2D cine imaging was performed during active synchrocyclotron ramp-up to assess real-world image quality under dynamic magnetic field conditions.

### ***CyberKnife System***

For the CyberKnife kV imaging system, the overall imaging guided delivery accuracy was assessed pre- and post-ramp-up of the magnet. The center position of each field was compared between the pre- and post-ramp-up measurements to evaluate the alignment accuracy of the imaging system.

# Results

## Magnetic Field Distribution

Comprehensive magnetic field mapping revealed the spatial distribution of the 10T synchrocyclotron's fringe field throughout the facility (Figure 1 and 2). The simulation predictions indicated the 5-gauss line extends approximately 8 meters left-right, 4 meters anterior-posterior and superior-inferior directions from the synchrocyclotron center, with directions as shown in Figures 1 and 2.

Table 1 lists the measured magnetic field values at the locations shown in Figures 1 and 2. The measured and simulated values agreed in trend but differed in magnitude. Across the 21 points outside the cyclotron room, the simulation exceeded the measurement at 17 points. The ViewRay vault entrance (denoted by capital letter Q in Figure 1) measured 1.7 gauss, with values decreasing to 0.85 gauss at the ViewRay operator console (not shown in Figures 1 or 2). Within the CyberKnife treatment area (not shown in Figures 1 or 2), measurements showed 0.4 gauss at the treatment couch position, imaging system, and robotic arm base locations. The nearest CyberKnife vault location was near the sink in the corner (denoted by capital letter S in Figure 1), measuring 1.9 gauss. The CyberKnife entrance (not shown in Figures 1 or 2) measured 0.65 gauss.

Simulated and measured field strengths were compared at the nine measurement points within the 5–50 gauss range (Table 1). The mean absolute difference was 3.7 gauss (range 1.0–7.2 gauss), and relative differences ranged from 8% to 70% (mean 38%). Absolute differences exceeded 5 gauss at three points, all with measured fields between 5 and 15.3 gauss. Field values inside the cyclotron room (756 and 477 gauss) are shown in Table 1 for reference and were excluded from this comparison. These differences indicate that the simulation gives an approximate estimate of the field rather than a precise one, so the planning values should be applied with a margin.

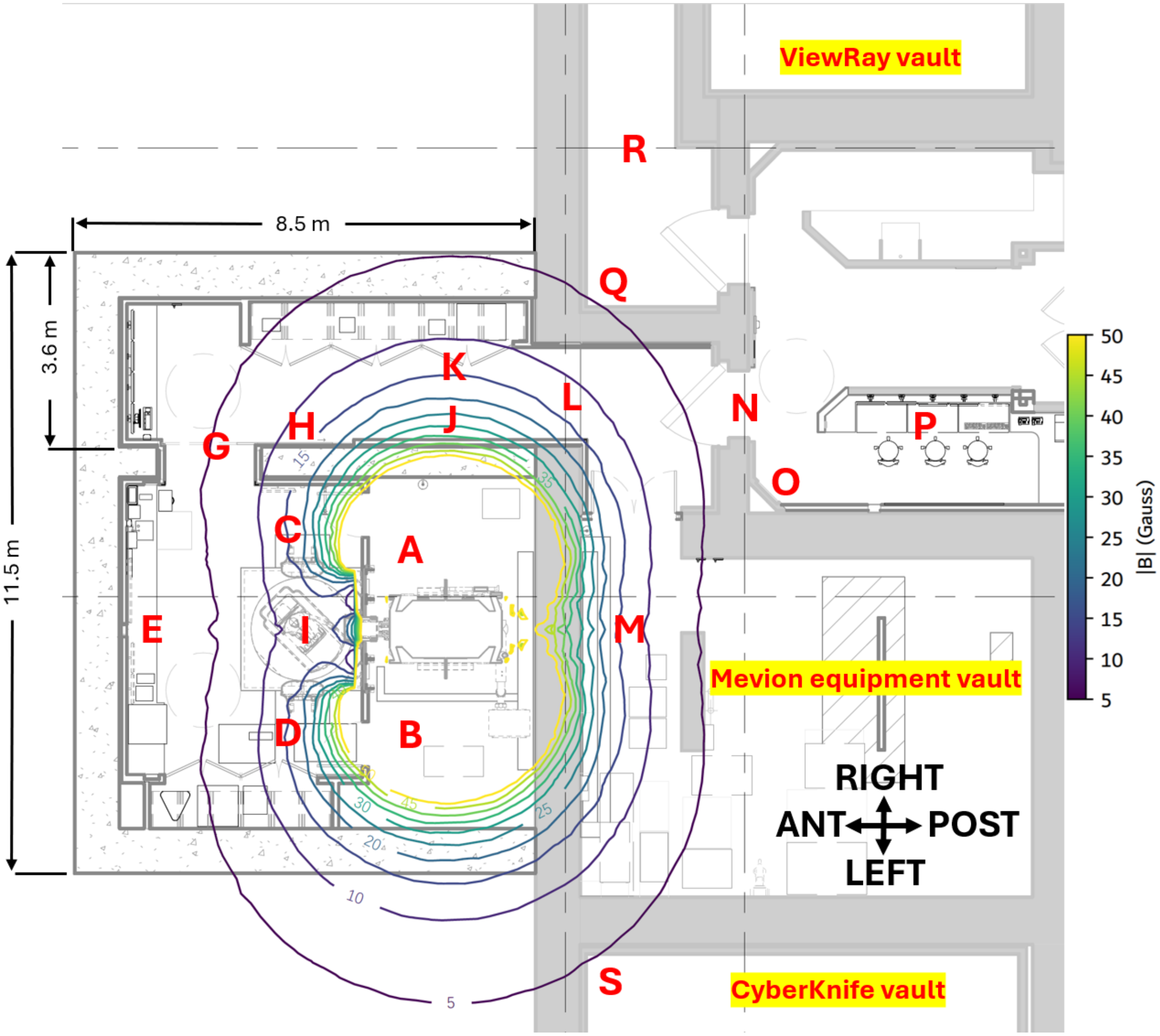

***Figure 1.*** Facility floor plan showing bird’s-eye view with measurement points indicated. Predicted isomagnetic field lines from simulation showing spatial distribution around the Mevion S250-FIT synchrocyclotron. The contour lines demonstrate the magnetic field strength, 5-50 gauss in 5 gauss increments, throughout the facility. Capital letters indicate measurement locations listed in Table 1.

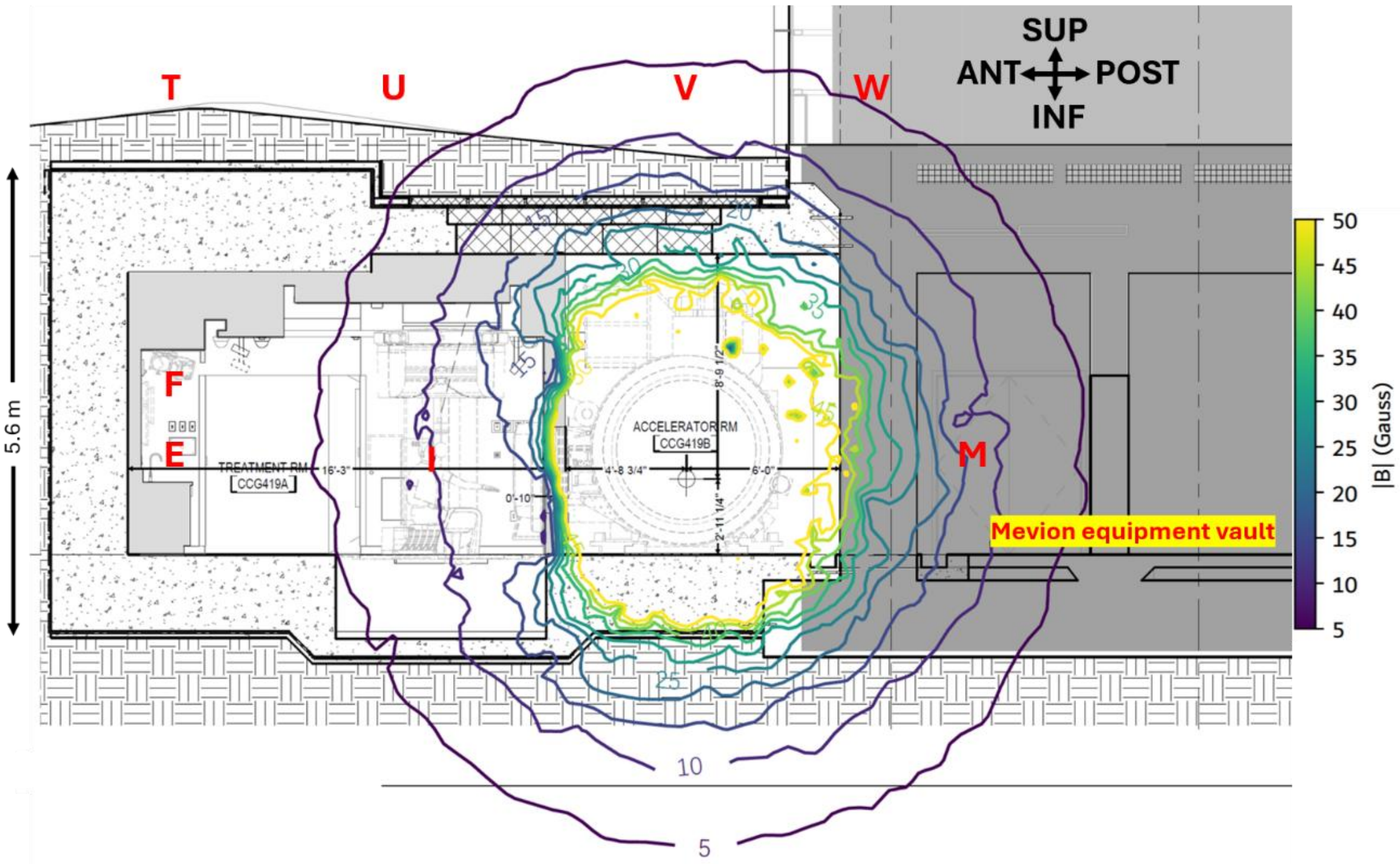

***Figure 2.*** Facility floor plan showing vertical cross-section view, with measurement points indicated. Predicted isomagnetic field lines from simulation showing spatial distribution around the Mevion S250-FIT synchrocyclotron. The contour lines demonstrate the magnetic field strength, 5-50 gauss in 5 gauss increments, throughout the facility. Capital letters indicate measurement locations listed in Table 1.

***Table 1.*** Measured magnetic field strengths at strategic facility locations corresponding to measurement points shown in Figures 1 and 2. Pre-ramp-up values represent baseline conditions, while post-ramp-up values indicate full field strength conditions.

| Point | Pre-ramp-up [gauss] | Post-ramp-up [gauss] | Simulation [gauss] |
| --- | --- | --- | --- |
| A | 3.32 | 756 | 726.0 |
| B | 3.5 | 477 | 510.7 |
| C | 1.95 | 12.04 | 15.2 |
| D | 2.22 | 12.51 | 15.2 |
| E | 0.55 | 5.09 | 3.0 |
| F | 0.3 | 2.04 | 2.9 |
| G | 0.6 | 3.56 | 5.3 |
| H | 2.24 | 7.18 | 10.6 |
| I | 1.83 | 8.57 | 12.1 |
| J | 3.21 | 15.3 | 22.5 |
| K | 1.61 | 6.68 | 11.8 |
| L | 0.91 | 5.05 | 10.5 |
| M | 3.09 | 12.29 | 13.3 |
| N | 0.44 | 1.78 | 2.7 |
| O | 0.31 | 1.54 | 2.0 |
| P | 0.38 | 1.28 | 1.0 |
| Q | 0.21 | 1.71 | 3.8 |
| R | 1.44 | 1.77 | 2.2 |
| S | 0.83 | 1.89 | 3.8 |
| T | 0.48 | 1.07 | 0.4 |
| U | 0.59 | 3.05 | 2.4 |
| V | 0.64 | 4.5 | 6.4 |
| W | 0.37 | 2.3 | 4.8 |

# Dosimetric Assessment Results

## *ViewRay MRIdian System*

Dosimetry data acquired (pre- and post-ramp-up) on the ViewRay system are summarized in Table 2. No meaningful changes in dosimetric performance were observed: CAX dose differences remained within 0.2%, field-size differences within 0.1 mm, and beam-profile differences within 0.1%. Dosimetry acquired during ramp-up is summarized in Supplementary Table S1. Across all three states, all parameters remained within tolerance. Relative to the pre-ramp-up baseline, the maximum change was 0.1% in CAX dose, flatness and symmetry of the 10×10 $cm^2$ field did not change, field size changed by no more than 0.01 cm, and gantry-angle constancy changed by 0.1 percentage points.

***Table 2.*** Dosimetric assessment for ViewRay.

| Metrics | Field Size (cm) @ Gantry Angle | Pre-ramp-up | Post-ramp-up |
| --- | --- | --- | --- |
| CAX dose (cGy/MU) | 4×4 @ 0° | 0.844 | 0.845 |
| | 10×10 @ 0° | 0.913 | 0.914 |
| | 20×24 @ 0° | 0.963 | 0.963 |
| | 20×24 @ 90° | 0.950 | 0.952 |
| | 20×24 @ 270° | 0.950 | 0.951 |
| Field Size (cm) | 4×4 @ 0° | 4.12×4.15 | 4.12×4.15 |
| | 10×10 @ 0° | 10.04×9.81 | 10.04×9.80 |
| | 20×24 @ 0° | 23.83×19.65 | 23.83×19.65 |
| | 20×24 @ 90° | 19.65×23.84 | 19.65×23.83 |
| | 20×24 @ 270° | 19.70×23.83 | 19.69×23.83 |
| Flatness (Y/X) | 4×4 @ 0° | 7.8%/9.4% | 7.8%/9.4% |
| | 10×10 @ 0° | 6.4%/6.5% | 6.4%/6.5% |
| | 20×24 @ 0° | 14.8%/12.5% | 14.8%/12.5% |
| | 20×24 @ 90° | 12.1%/14.3% | 12.2%/14.4% |
| | 20×24 @ 270° | 12.2%/14.5% | 12.2%/14.5% |
| Symmetry (Y/X) | 4×4 @ 0° | 0.8%/-1.5% | 0.7%/-1.6% |
| | 10×10 @ 0° | 0.5%/0.7% | 0.5%/0.7% |
| | 20×24 @ 0° | -1.0%/0.7% | -1.0%/0.7% |
| | 20×24 @ 90° | 0.6%/0.8% | 0.7%/0.8% |
| | 20×24 @ 270° | -1.4%/-0.9% | -1.4%/-0.8% |

Figure S1 in Supplementary Materials shows an example of the overlaid beam profiles for the 20x24 $cm^2$ field. The pre- and post-ramp-up curves are nearly indistinguishable across the field and penumbra regions, indicating no measurable change in profile shape, flatness, or symmetry.

## *CyberKnife System*

Dosimetric data acquired from the CyberKnife pre- and post-ramp-up are summarized in Table 3. As with the ViewRay, no significant deviations outside of normal measurement variation were observed. Routine QA checks acquired during ramp-up are summarized in Supplementary Table S2. Relative to the pre-ramp-up baseline, the raw charge for 200 MU changed by at most 0.2%, profile flatness changed by at most 0.13 percentage points, and the TPR changed by at most 0.1% from baseline. The pre- and post- field measurements for each condition are shown in Figures S2-S5 in the Supplementary Materials, which show no noticeable difference between the pre- and post- field measurements.

***Table 3.*** Dosimetric assessment for CyberKnife

| Metric | Field Size (mm) | Angle | Pre-ramp-up | Post-ramp-up |
| --- | --- | --- | --- | --- |
| CAX dose (cGy/MU) | 7.5 cone | 0 | 0.537 | 0.538 |
| | | 90 | 0.425 | 0.424 |
| | 115 x 100.1 | 0 | 0.797 | 0.798 |
| | 80 x 100.1 | 90 | 0.611 | 0.611 |
| Field Size (mm) | 7.5 cone | 0 | 7.70 x 7.74 | 7.71 x 7.73 |
| | | 90 | 8.72 x 8.76 | 8.71 x 8.75 |
| | 115 x 100.1 | 0 | 114.54 x 98.05 | 114.59 x 98.06 |
| | 80 x 100.1 | 90 | 90.8 x 110.8 | 90.8 x 110.8 |
| Flatness (Y/X) | 7.5 cone | 0 | 17.13% / 16.11% | 17.09% / 16.13% |
| | | 90 | 17.58% / 16.66% | 17.60% / 16.61% |
| | 115 x 100.1 | 0 | 10.64% / 10.10% | 10.85% / 10.05% |
| | 80 x 100.1 | 90 | 10.67% / 6.71% | 10.77% / 6.54% |
| Symmetry (Y/X) | 7.5 cone | 0 | 0.90% / 0.82% | 0.85% / 0.45% |
| | | 90 | 0.97% / 0.82% | 1.14% / 0.58% |
| | 115 x 100.1 | 0 | 1.10 %/ 0.80% | 1.37% / 0.79% |
| | 80 x 100.1 | 90 | 2.66% / 0.58% | 2.73% / 0.87% |

## Image Quality Assessment Results

### *ViewRay MRIdian System*

Table 4 summarizes the quantitative image quality results pre- and post-ramp up, and without and with RF. Observed differences were small and consistent with measurement uncertainty, coil setup variability, and day-to-day repeatability.

***Table 4.*** Image Quality Assessment for ViewRay. d200/d350: 200mm diameter/350mm diameter. d240/d150: 240mm diameter/150mm diameter. ESF: edge spread function, PSF: the point spread function.

| Metrics | | Pre-ramp-up | Post-ramp-up without RF | Post-ramp-up with RF |
| --- | --- | --- | --- | --- |
| Image distortion (d200/d350) | Maximum distortion (mm) | 0.310/1.470 | 0.330/1.510 | 0.290/1.460 |
| | Mean distortion top 10% (mm) | 0.270/0.960 | 0.290/0.960 | 0.280/0.940 |
| SNR | | 47.5 | 43.6 | 43.6 |
| Feature set uniformity (d240/d150) | Normalized std | 0.110/0.220 | 0.110/0.230 | 0.110/0.220 |
| | Normalized spread | 0.330/0.680 | 0.380/0.700 | 0.380/0.690 |
| Slice thickness (mm) | | 2.9 | 2.9 | 2.9 |
| Resolution | ESF Col 10-90 width (mm) | 1.820 | 1.780 | 1.790 |
| | ESF Row 10-90 width (mm) | 2.190 | 2.070 | 2.090 |
| | PSF Horizontal FWHM (mm) | 2.300 | 2.320 | 2.270 |
| | PSF Vertical FWHM (mm) | 2.470 | 2.530 | 2.460 |

The table below shows the time elapsed and the cF change relative to the pre-ramp-up value. A roughly linear cF shift was observed, likely due to changes in the Mevion S250-FIT’s fringe magnetic field.

***Table 5.*** Time elapsed cF change in Hz.

| Time delta (H:MM) | cf delta from pre-ramp-up (Hz) |
| --- | --- |
| 0:00 | 0 |
| 0:15 | 38 |
| 0:30 | 151 |
| 0:45 | 272 |
| 1:00 | 328 |
| 1:15 | 382 |

The average field inhomogeneity increased from 4.2 to 4.7 ppm from pre-ramp-up to post-ramp-up, indicating degraded field homogeneity when Mevion S250-FIT was operating.

### ***CyberKnife System***

The CyberKnife targeting remained consistent after the magnet was ramped up. Table 6 shows the beam center point relative to the center of the device. Note that the beam centers were manually placed in the QA plans used for these measurements, so the beam center is not expected to align exactly with the device center.

***Table 6.*** Targeting Accuracy Assessment for CyberKnife.

| | Field Size (mm) | Angle | Difference (pre- and post-ramp-up) in center offset (mm) |
| --- | --- | --- | --- |
| Field Center X,Y (mm) | 7.5 | 0 | 0.01, -0.17 |
| | | 90 | -0.02, -0.17 |
| | 115 x 100.1 | 0 | -0.08, -0.07 |
| | 80 x 100.1 | 90 | 0.02, 0.02 |

# Discussion

This study provides a comprehensive assessment of magnetic field effects from a compact 10T superconducting synchrocyclotron on adjacent radiotherapy systems in a clinical setting. In this configuration, the self-shielded synchrocyclotron provided adequate magnetic containment for the adjacent ViewRay and CyberKnife systems at steady state.

Our findings align with the work of Cheng et al., who reported no MRI interference from a Mevion S250 system at similar separation distances[8]. Our study extends these findings to multiple treatment modalities and includes a quantitative assessment of both dosimetric and image quality parameters. The magnetic field measurements are consistent with manufacturer specifications and demonstrate the effectiveness of passive magnetic shielding incorporated in the S250-FIT design.

The theoretical framework established by Hofman et al. provides important context for our measurements[9]. Their work demonstrated that cyclotron magnetic fringe fields behave as magnetic dipolar fields at distances greater than five times the coil size, enabling accurate prediction of field strength and spatial gradients from single measurements. Our measured values validate these theoretical predictions, with the dipolar model accurately representing the spatial distribution observed in our facility. The 10T synchrocyclotron studied here produces field gradients that, while higher in magnitude than the 18 MeV cyclotron studied by Hofman et al., follow similar spatial decay patterns. This confirms the applicability of dipolar field modeling for compact superconducting synchrocyclotrons used in proton therapy.

The observed magnetic field distribution provides practical guidance for facility planning. The 5-gauss line, historically considered the critical threshold for sensitive electronic equipment, extends 8 meters from the synchrocyclotron center. In the absence of proton-therapy-specific magnetic field standards, we used the MRI standard IEC 60601-2-33 to establish safety benchmarks[17]. This distance encompasses typical adjacent vault configurations, yet our measurements demonstrate that properly designed equipment can operate effectively within this environment. However, while the 5-gauss threshold has been the traditional benchmark for equipment safety, current guidelines[17] have evolved to address cardiac device safety at higher field strengths. Specifically, the 9-gauss line has emerged as a critical consideration for patient safety, as some modern cardiac devices have restrictions at field strengths as low as 9 gauss. This 9-gauss boundary extends into patient maze areas and near treatment isocenters where patients with cardiac devices may be present, requiring careful evaluation of magnetic field exposure in these clinical spaces.

Simulated and measured values differed most at lower field strengths. We did not perform a dedicated investigation of the causes of these differences. Such a study would require detailed characterization of the model geometry and material properties, as well as the surrounding building structures, which is difficult to carry out in an operating clinical facility. We judged that the effort of this scale would not offer a clinical benefit proportionate to its cost. Possible contributors, which we have not verified, include simplifications in the model geometry and material properties, uncertainty in gaussmeter positioning and orientation, and nearby ferromagnetic structures that are not fully represented in the model.

The diagonal positioning of adjacent vaults in our facility may not represent all clinical scenarios. Based on the isomagnetic field distribution patterns, facilities with left/right or front/back adjacent vault configurations may experience different magnetic field exposures. The elliptical nature of the isomagnetic field lines suggests that vault positioning relative to the synchrocyclotron orientation significantly impacts field exposure levels. Future facility designs should consider the specific isomagnetic field patterns when planning vault arrangements. The diagonal configuration used in our study appears to provide favorable positioning by avoiding the primary magnetic field axis directions.

Because measurable perturbations were observed in ViewRay’s cF, it is not recommended to do synchrocyclotron magnet ramp-up when the ViewRay is in use. cF shifts of the magnitude reported in this work may degrade image quality and contribute to artifacts. We provided two examples of such artifacts (Figure S6 in Supplementary Materials) in form of banding as acquired on 2D cine MRI while the Mevion S250-FIT magnet was ramping-up. These artifacts are plausibly attributable to the ramp-induced central frequency changes and associated off-resonance effects.

Although all of the MagPhan image QA metrics passed, field-inhomogeneity-related banding artifacts were observed (Figure S7 in Supplementary Materials). These findings suggest that additional shimming may be warranted to compensate for these changes.

Several limitations should be acknowledged. First, all measurements were obtained at a single facility with one Mevion S250-FIT, one ViewRay MRIdian, and one CyberKnife system, in a diagonal vault arrangement. The magnetic field distribution, interference magnitudes, and safety margins reported here are specific to this configuration. Facilities with left-right or front-back adjacent vaults, different separation distances, or different synchrocyclotron orientations may experience different exposures and should perform facility-specific assessments. Second, the internal QA devices and imaging hardware of the Mevion system could not be assessed during ramp-up, because the machine cannot be operated in that state. Extensive commissioning of the device, including dosimetry and imaging, was performed in the ramped-up state and showed no issues. The system has also been in clinical operation for six months in this state without any observed problems. These commissioning results are reported separately[4]. Third, clinical follow-up covers approximately six months of operation, and longer-term monitoring is needed to confirm sustained stability. Despite these constraints, the measurement methodology, simulation validation approach, and quantitative benchmarks are transferable and may serve as a framework for similar assessments at other facilities.

# Conclusions

In this facility, the Mevion S250-FIT magnetic field remained within the tolerances evaluated for clinical operation, and steady-state dosimetry and imaging of the adjacent ViewRay and CyberKnife systems showed no measurable impact. During magnet ramp-up, however, the rate of field change produced central frequency shifts and banding artifacts on the ViewRay MRI, so we recommend avoiding ramp-up during ViewRay imaging. Cardiac device patients require consideration where the 9-gauss line extends. These findings are specific to the equipment, vault layout, and separation distances evaluated here, and facilities with different configurations should perform their own assessments. The methodology provides a framework for such assessments.